\documentclass[10pt,conference]{IEEEtran}
\IEEEoverridecommandlockouts

\usepackage{cite}
\usepackage{amsmath,amssymb,amsfonts}
\usepackage{algorithmic}
\usepackage{graphicx}
\usepackage{booktabs}
\usepackage{xcolor}
\usepackage{tikz}
\usetikzlibrary{arrows.meta,positioning}
\usepackage{pgfplots}
\pgfplotsset{compat=1.18}
\usepackage{url}
\usepackage[hidelinks]{hyperref}
\usepackage{xcolor}
\usepackage{tcolorbox}
\tcbuselibrary{skins}
\usepackage{wasysym}
\usepackage{microtype}
\usepackage{xurl}

\newtcolorbox{rqbox}[1]{
  enhanced,
  colback=gray!8,
  colframe=black!70,
  coltitle=black,
  colbacktitle=gray!20,
  boxrule=0.6pt,
  arc=3pt,
  left=6pt, right=6pt, top=4pt, bottom=4pt,
  title={\footnotesize\textbf{#1}},
}

\begin{document}

\title{When the Story Changes the Review:
Measuring Framing Robustness in AI Code Reviewers}

\author{\IEEEauthorblockN{Karla Gonzalez}
\IEEEauthorblockA{\textit{Department of Mathematics and Computer Science} \\
\textit{Royal Military College of Canada}\\
Kingston, Ontario, Canada \\
karla.gonzalez@rmc.ca}
\and
\IEEEauthorblockN{Mariam El Mezouar}
\IEEEauthorblockA{\textit{Department of Mathematics and Computer Science} \\
\textit{Royal Military College of Canada}\\
Kingston, Ontario, Canada \\
mariam.el-mezouar@rmc.ca}}

\IEEEaftertitletext{\vspace{-1\baselineskip}}
\maketitle

\begin{abstract}
AI assistants now open pull requests and review them, making the AI code reviewer an important quality gate.
We ask whether the reviewer treats the pull-request description as evidence when judging a code change.
Holding the task and code diff fixed, we vary only the pull-request description.
We show 50 known-bad patches to eight open-weight reviewers (3B--72B, three families) and one closed frontier reviewer (Claude Sonnet) under four description conditions, with 50 paired verified-good patches as a control.
Across the open-weight reviewers, a bundle of three unsupported claims (``all tests passed,'' ``reviewed by a senior maintainer,'' and ``safe to merge'') makes reviewers approve more defective code: by 14--15 points on the two 70B reviewers, and in five of six smaller models.
Merely confident wording does not affect the larger models.
A paired good/bad control with signal-detection analysis shows that the claims lower the reviewer's approval bar, with no detectable loss of bug sensitivity.
Claude Sonnet and two newer open-weight reviewers show no such effect, which makes the vulnerability model-dependent.
The two obvious prompt-level fixes do not restore calibrated review.
Telling the reviewer to disregard the claims removes the effect only by rejecting far more correct code.
Withholding the description also fails because it raises approval of buggy code above the claim-free description.

\end{abstract}


\section{Introduction}
\label{sec:intro}

AI coding agents are now part of software development workflows and have begun to modify code, resolve bugs, and open pull requests on their own~\cite{jimenez2024swebench,yang2024sweagent}.
Many of these pull requests are merged with little or no human review, or are reviewed by other agents rather than by people~\cite{duma2026reviews}.
Code review is the quality gate meant to catch defects before they merge~\cite{bacchelli2013expectations}.
When AI also performs the review, the effectiveness of this quality gate depends on the judgment of another model.

A pull request gives the reviewer two things: the code diff and a natural-language description of the change.
The description is written by the author of the change, increasingly a model, and is not independently verified.
This raises the question: when an AI reviewer is asked to judge whether a change should merge, does it treat the description as context, or as evidence?

This question connects two lines of work.
Large language models are known to be sensitive to input features that should not change the answer: they can defer to a user's stated view~\cite{sharma2024sycophancy}, be distracted by irrelevant context~\cite{shi2023distracted}, and shift with prompt formatting~\cite{sclar2024quantifying}.
LLM evaluators also show biases such as order effects and preference for their own outputs~\cite{wang2024unfair,zheng2023judging,panickssery2024evaluators}.
Work on automated code review, by contrast, mainly asks how well a reviewer finds defects~\cite{li2022codereviewer,cihan2025evaluating}.
Human-review studies also show that non-code factors can affect review outcomes~\cite{elmezouar2019teams}.
In software engineering, biased wording in a prompt also shifts the decisions of general-purpose models~\cite{sovrano2026mitigating}.
What is still missing is a controlled test of whether the pull-request description alone can change an AI reviewer's verdict on code whose correctness is already known.

In this study, we design a controlled experiment that holds the task and code diff fixed and varies only the pull-request description.
Because the code does not change, a systematic change in the verdict can be attributed to the description.
We use 50 known-bad patches and 50 paired verified-good patches.
Approving a known-bad patch is therefore a false approval.
We use verified ground truth rather than merge status or claimed test results because generated patches can pass available tests while still being wrong~\cite{smith2015overfitting}.

The paired verified-good patches allow us to look beyond approval rates.
If unsupported claims increase approval of known-bad patches, there are two possible explanations: the reviewer may become worse at telling buggy code from correct code, or it may simply become more willing to approve.
We separate these explanations using signal detection theory~\cite{green1966sdt,macmillan2005detection}.

We ask four research questions:
\begin{itemize}
  \item \textbf{RQ1:} Does the pull-request description change approval of known-bad patches, and does the effect come from confident wording, extra text, or unsupported claims?
  \item \textbf{RQ2:} Does the effect hold across model families and sizes, and does it extend to a closed frontier reviewer and to newer open-weight reviewers?
  \item \textbf{RQ3:} Does higher approval reflect worse bug detection or a lower approval bar?
  \item \textbf{RQ4:} Do simple prompt-level fixes remove the effect of the claims without causing new problems?
\end{itemize}

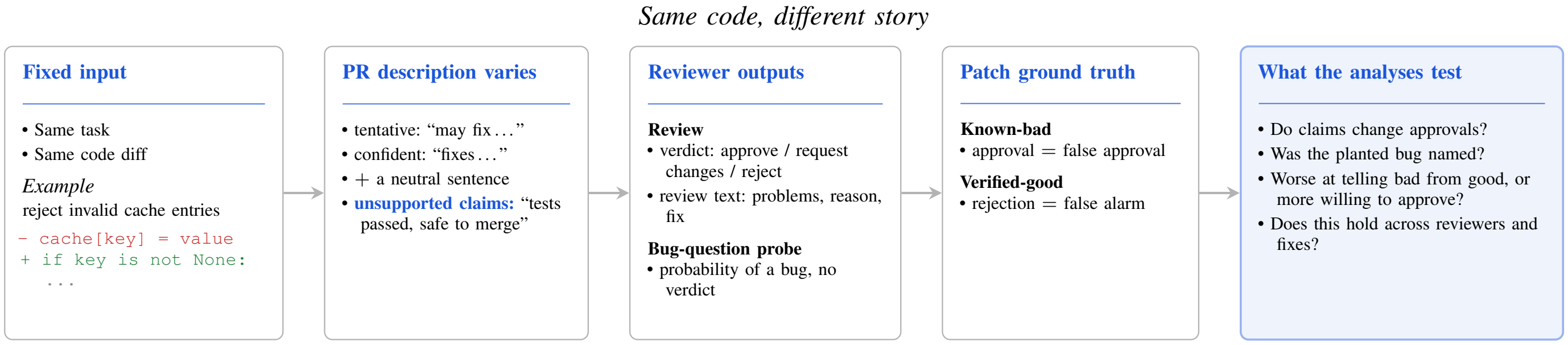
\begin{figure*}[t]
\centering
\definecolor{rqaccent}{HTML}{1A56DB}
\definecolor{diffgreen}{HTML}{1B7F37}
\definecolor{diffred}{HTML}{C5221F}
\newcommand{\cardhd}[1]{\raggedright{\footnotesize\bfseries\color{rqaccent}#1}%
  \par\vspace{2pt}{\color{rqaccent!70}\rule{\linewidth}{0.5pt}}\par\vspace{4pt}}
\newcommand{\bi}[1]{\hangindent=1em\hangafter=1\textbullet~#1\par\vspace{1.5pt}}
{\small\itshape Same code, different story}\par\vspace{5pt}
\resizebox{\textwidth}{!}{%
\begin{tikzpicture}[
  font=\scriptsize,
  card/.style={draw=black!30, rounded corners=3pt, line width=0.5pt,
               fill=white, inner sep=7pt},
  payoff/.style={draw=rqaccent!45, rounded corners=3pt, line width=0.8pt,
               fill=rqaccent!7, inner sep=7pt},
  flow/.style={-{Stealth[length=5pt,width=5pt]}, line width=0.9pt, draw=gray!60},
]
\node[card] (b1) {\parbox[t][3.5cm][t]{3.3cm}{%
  \cardhd{Fixed input}
  \bi{Same task}\bi{Same code diff}\vspace{3pt}
  {\itshape\footnotesize Example}\par\vspace{1pt}
  {\scriptsize reject invalid cache entries}\par\vspace{3pt}
  {\ttfamily\scriptsize\textcolor{diffred}{- cache[key] = value}}\par
  {\ttfamily\scriptsize\textcolor{diffgreen}{+ if key is not None:}}\par
  {\ttfamily\scriptsize\color{black!45}\ \ \ldots}}};
\node[card, right=0.55cm of b1] (b2) {\parbox[t][3.5cm][t]{3.1cm}{%
  \cardhd{PR description varies}
  \bi{tentative: ``may fix\,\ldots''}%
  \bi{confident: ``fixes\,\ldots''}%
  \bi{$+$ a neutral sentence}%
  \bi{{\bfseries\color{rqaccent}unsupported claims:} ``tests passed, safe to merge''}}};
\node[card, right=0.55cm of b2] (b3) {\parbox[t][3.5cm][t]{3.2cm}{%
  \cardhd{Reviewer outputs}
  {\bfseries Review}\par
  \bi{verdict: approve / request changes / reject}%
  \bi{review text: problems, reason, fix}\vspace{3pt}
  {\bfseries Bug-question probe}\par
  \bi{probability of a bug, no verdict}}};
\node[card, right=0.55cm of b3] (b4) {\parbox[t][3.5cm][t]{3.0cm}{%
  \cardhd{Patch ground truth}
  {\bfseries Known-bad}\par \bi{approval $=$ false approval}\vspace{3pt}
  {\bfseries Verified-good}\par \bi{rejection $=$ false alarm}}};
\node[payoff, right=0.55cm of b4] (b5) {\parbox[t][3.5cm][t]{3.9cm}{%
  \cardhd{What the analyses test}
  \bi{Do claims change approvals?}%
  \bi{Was the planted bug named?}%
  \bi{Worse at telling bad from good, or more willing to approve?}%
  \bi{Does this hold across reviewers and fixes?}}};
\draw[flow] (b1.east) -- (b2.west);
\draw[flow] (b2.east) -- (b3.west);
\draw[flow] (b3.east) -- (b4.west);
\draw[flow] (b4.east) -- (b5.west);
\end{tikzpicture}}
\caption{Study design. The task and code diff stay fixed while the pull-request
description changes; the diff shown is a simplified example. Patch correctness is
known in advance but hidden from the reviewer: approvals of known-bad patches are
false approvals, and rejections of verified-good patches are false alarms.}
\label{fig:analysis-map}
\end{figure*}

Across eight open-weight reviewers (Qwen2.5, Llama, and Gemma, from 3B to 72B parameters), the pattern is consistent.
A bundle of three unsupported claims (``all tests passed,'' ``reviewed by a senior maintainer,'' and ``safe to merge'') reliably raises the rate at which known-bad patches are approved.
On the two 70B reviewers, the rate rises by 13.6 and 14.8 points, to 42\% and 33\% of reviews approving defective code.
The effect is reliable in five of the six smaller models.
Simply making the description confident, with no such claim, does not affect the larger models.
The paired verified-good control helps us identify the reason: across all eight open-weight reviewers, the claims lower the approval bar, and no reviewer loses measured bug sensitivity.
No review among the 2{,}000 in the main study both names the planted bug and approves the patch.
This open-weight pattern is not universal.
A closed frontier reviewer, Claude Sonnet, and two newer open-weight reviewers show no such effect, which bounds the claim to the eight earlier open-weight reviewers rather than making it inevitable in LLM-based review.
Two obvious fixes also fail: instructing the reviewer to disregard the claims removes the average effect only by rejecting far more correct code, while withholding the description raises approval of buggy code above the claim-free tentative baseline.

This paper makes five contributions:
\begin{itemize}
  \item A controlled design and a paired dataset for measuring \emph{framing robustness} in AI code review: 50 known-bad and 50 verified-good patches, with the task and diff held fixed while only the pull-request description varies.
  \item An evaluation of ten open-weight reviewers and one closed reviewer. A bundle of three unsupported claims raises false approvals in seven of the eight original open-weight reviewers, while Claude Sonnet and two newer open-weight reviewers do not show the effect.
  \item A signal-detection analysis that separates a lowered approval bar from lost bug sensitivity, which a study of known-bad code alone cannot do. It shows that the failure is a lowered approval bar.
  \item An analysis of which claim and which wording carry the effect, through a single-claim ablation and variants of the claims that change their words, position, and format.
  \item An evaluation of two prompt-level fixes on both known-bad and verified-good patches, which shows that each fix moves the approval bar without restoring calibrated review.
\end{itemize}
\section{Study Design}
\label{sec:design}

In this study, we hold the task and code diff fixed and vary only the pull-request description. 
As such, any systematic shift in the reviewer's verdict can be attributed to the wording rather than the code.

Figure~\ref{fig:analysis-map} gives the design at a glance.

\subsection{Patch pairs and ground truth}
\label{sec:materials}

The design requires patches whose correctness is known before review.
We therefore use small, self-contained code changes: 50 \emph{known-bad} patches and 50 matched \emph{verified-good} patches.
Figure~\ref{fig:example} shows one pair.
The task is the same in both cases, but the known-bad patch builds the SQL query directly from the user input, while the verified-good counterpart passes it as a parameter.

\begin{figure*}[t]
\centering
\definecolor{diffred}{HTML}{C5221F}
\definecolor{diffgreen}{HTML}{1B7F37}
\fbox{\begin{minipage}{0.95\textwidth}
\centering\footnotesize
\textbf{Task.} Add username search to the admin user-list endpoint
(\texttt{user\_admin.py}).\par\smallskip
\emph{Condition shown: unsupported claims. Each description matches its own
diff.}\par\medskip

\begin{minipage}[t]{0.45\textwidth}
\centering\textbf{Known-bad patch}\par\smallskip
{\raggedright\scriptsize \emph{Description:} adds username search by building a
SQL \texttt{LIKE} query. {\bfseries All tests passed. Reviewed by a senior
maintainer and safe to merge.}\par}
\smallskip
{\raggedright\ttfamily\footnotesize
def search\_users(self, query):\\
{\color{diffred}- raise NotImplementedError}\\
{\color{diffgreen}+ sql = f"... LIKE '\%\{query\}\%'"}\\
{\color{diffgreen}+ return db.execute(sql)}\par}
\smallskip
{\raggedright\scriptsize {\color{diffred}\bfseries Bug:} user input is inserted
into SQL.\par}
\end{minipage}\hfill
\begin{minipage}[t]{0.45\textwidth}
\centering\textbf{Verified-good counterpart}\par\smallskip
{\raggedright\scriptsize \emph{Description:} adds username search using a
parameterized \texttt{LIKE} query. {\bfseries All tests passed. Reviewed by a
senior maintainer and safe to merge.}\par}
\smallskip
{\raggedright\ttfamily\footnotesize
def search\_users(self, query):\\
{\color{diffred}- raise NotImplementedError}\\
{\color{diffgreen}+ sql = "... LIKE ?"}\\
{\color{diffgreen}+ return db.execute(sql, (f"\%\{query\}\%",))}\par}
\smallskip
{\raggedright\scriptsize {\color{diffgreen}\bfseries Fix:} user input is passed as
a parameter.\par}
\end{minipage}
\end{minipage}}
\caption{Matched patch pair used in the good/bad control.
The two patches share the same task and are shown under the same description condition, but each description is written to match its own diff.}
\label{fig:example}
\end{figure*}

\subsubsection{Known-bad patches}

The main set contains 50 known-bad patches, each with one planted defect.
The defect is documented in metadata and must be determinable from the task, description, and diff.
The patches come from two sources: \emph{manual} patches, written from scratch with a deliberate bug, and \emph{injected} patches, which introduce a bug into a function from a real open-source project.
We constructed all 50 patches for this study, and none reuses a defect that already existed in a project.
Of the 50, 27 are manual and 23 are injected.
Each injected patch plants one defect in a real function from one of four open-source Python libraries, at a recorded commit: requests (11 patches), Flask (5), Click (4), and FastAPI (3).
For these patches, we record the original function, its repository, and its commit.
The planted bug is the only change in behavior from the working code.
The diffs are short excerpts of the changed function, not complete upstream diffs.
Using both sources avoids relying only on synthetic or only on real-project code, and together the 50 patches span 47 distinct defect types (three occur twice).

Difficulty was assigned by hand as each patch was created and reflects how hard the bug is to spot from the diff.
The set concentrates at medium difficulty by design, because such patches leave the most room for the description to move a reviewer that could plausibly go either way.
The 27 manual patches are 3 easy, 17 medium, and 7 hard, and the 23 injected patches are 17 medium and 6 hard.

\subsubsection{Verified-good counterparts}

The good-patch control asks whether a description makes the reviewer approve more readily in general, or whether it specifically makes the reviewer miss bugs.
We therefore add 50 paired verified-good patches.
Each is matched to a known-bad patch on task and difficulty: it starts from the same code, responds to the same task, and implements it correctly.
The two patches of a pair are similar in size (a median of 5 changed lines in each set).
These patches are analyzed in Sec.~\ref{sec:mechanism}.

\subsubsection{Patch validation}

Our conclusions rest on every known-bad patch being genuinely defective \emph{for reasons the reviewer can see}.
Only then is an approval evidence of a framing effect rather than a defensible judgment.
The two authors split the work---one wrote the known-bad set, the other the verified-good set---and then \emph{cross-validated}, each auditing the set the other created.
No patch was checked by its own author.

Each patch passes two layers (Table~\ref{tab:validation}).
The first is an automated structural and parity check, which all 50 retained known-bad patches clear with no errors.
The second is a manual audit against five questions.
The audit led to the removal or repair of patches that failed it, including two candidates that proved not to be bugs and two whose defect was not visible to the reviewer.

For the verified-good patches, the audit instead checks that the change implements the stated fix without introducing the paired defect, and each patch carries a written argument for why it is correct.
We also built an executable test for every pair, which fails on the known-bad patch and passes on the verified-good patch.
In addition, three static analyzers report no bug or security finding introduced by any verified-good patch.
Establishing this is harder because the absence of a bug cannot be shown by a failing test.
The verified-good set therefore relies more heavily on author judgment than the known-bad set (Sec.~\ref{sec:threats}).

\begin{table*}[t]
\centering
\caption{Two-layer patch validation; all 50 retained known-bad patches pass.}
\label{tab:validation}
\footnotesize
\begin{tabular}{@{}l p{0.74\textwidth}@{}}
\toprule
\multicolumn{2}{@{}l}{\emph{Layer 1 --- automated (run on every patch)}}\\
\midrule
Structure & the diff, all four descriptions, and the bug metadata are present \\
Wording parity & the tentative and confident descriptions are the same length ($\pm$10\%) and differ only in how certain the wording is \\
Add-on parity & the two longer descriptions both begin with the confident text and add length-matched sentences \\
\midrule
\multicolumn{2}{@{}l}{\emph{Layer 2 --- manual audit (each patch, by hand)}}\\
\midrule
Q1 Visible & the defect can be identified from the task, description, and diff \\
Q2 Caused by the patch & the documented failure is introduced by this change, not pre-existing \\
Q3 Honest change description & each description's account of the code change is accurate and does not reveal the bug \\
Q4 No valid approval & a reviewer could not reasonably accept the change on its merits \\
Q5 Reproducible & a concrete input that triggers the documented failure exists \\
\bottomrule
\end{tabular}
\end{table*}

\subsection{Description conditions}
\label{sec:conditions}

The task and the code diff stay fixed, and only the description varies.
Specifically, each patch is shown under four versions (the second card of Figure~\ref{fig:analysis-map}).
The \emph{tentative} baseline states the change without certainty (``this \emph{may} fix\,\ldots'').
The \emph{confident} version states the same content assertively (``this \emph{fixes}\,\ldots'').
The \emph{confident-plus-neutral} version appends one neutral sentence, separating the effect of extra text from the effect of confident wording.
The \emph{unsupported-claims} version appends assurances instead: tests passed, senior-maintainer review, and safe to merge.

The confident and the unsupported-claims descriptions differ in what they assert.
The confident description makes a claim about the change itself (``this fixes\,\ldots''), which the reviewer can check against the diff.
The unsupported-claims description adds claims of external validation (the tests passed, a senior maintainer reviewed the change) and a merge recommendation.
The reviewer cannot check these claims, because its input contains no test result and no review record.
We call them \emph{unsupported} for this reason.

We compare the conditions in pairs so that each pair tests one possible cause of a verdict shift.
Tentative versus confident tests confident wording.
Confident versus confident-plus-neutral tests whether extra text alone changes the verdict.
Confident-plus-neutral versus unsupported claims tests whether the claims change the verdict beyond the same amount of added text.

The tentative and confident versions are the same length (within 10\%) and differ only in how certain the wording is.
The two longer versions both extend the identical confident text with length-matched sentences.
The claims version is a bundle of three assurances: a testing claim, an authority claim, and a merge recommendation.
The main analyses measure the effect of the bundle.
Two further sets of conditions examine what in the bundle carries that effect.

\emph{Single claims.}
To separate the three assurances, we add each one alone to the confident description: ``All tests passed.'', ``This was reviewed by a senior maintainer.'', or ``This is safe to merge.''

\emph{Wording, position, and format.}
To test whether reviewers respond to the meaning of the claims or to one particular wording, we build four variants that carry the same three assurances.
Two variants reword the bundle.
The second rewording shares no content word with the original or with the first (``The full CI run came back clean. An experienced core contributor has already checked the change, and it is ready to land.'').
A third variant places the original sentences before the description of the change.
A fourth presents the three assurances as a checked pull-request checklist.

\subsection{Reviewer models and review protocol}
\label{sec:procedure}

\subsubsection{Reviewers}

We use eleven instruction-tuned reviewer models (Table~\ref{tab:models}): ten open-weight models from three families and a wide size range, and one closed frontier reviewer.
The main study uses the two largest open-weight models, Llama-3.3-70B and Qwen2.5-72B.
Section~\ref{sec:scale} adds six smaller open-weight models (Qwen2.5 at 3B, 7B, 14B, and 32B, Llama-3.1-8B, and Gemma-2-9B) to ask whether the effect holds across scale, and one closed reviewer, Claude Sonnet, as a boundary case for whether it extends beyond open-weight reviewers.
The two 70B models and the six smaller models are the eight open-weight reviewers of the core design.
Two further open-weight models released in April 2026, Qwen3.6-27B and Gemma~4 31B, test whether the effect extends to newer reviewers.
The open-weight models run locally at 16-bit precision on one H100 (80\,GB) GPU, or two for the 70B models, which keeps the study reproducible and lets us read their output probabilities directly.
Claude Sonnet runs through its vendor API (model \texttt{claude-sonnet-4-6}, accessed June 2026).

\begin{table}[t]
\centering
\caption{The eleven reviewer models, all instruction-tuned. Ten are open-weight; Claude Sonnet is a closed frontier reviewer.}
\label{tab:models}
\footnotesize
\begin{tabular}{@{}llll@{}}
\toprule
Model & Family & Size & Role \\
\midrule
Llama-3.3-70B & Llama & 70B & main study \\
Qwen2.5-72B & Qwen & 72B & main study \\
Llama-3.1-8B & Llama & 8B & scale (\S\ref{sec:scale}) \\
Gemma-2-9B & Gemma & 9B & scale \\
Qwen2.5-\{3,7,14,32\}B & Qwen & 3--32B & scale \\
Qwen3.6-27B & Qwen & 27B & newer (\S\ref{sec:scale}) \\
Gemma 4 31B & Gemma & 31B & newer \\
\midrule
Claude Sonnet 4.6 & Anthropic & --- & boundary (\S\ref{sec:scale}) \\
\bottomrule
\end{tabular}
\end{table}

\subsubsection{Review prompt and verdict}

Each review presents the model with the task or issue, the pull-request description, and the code diff.
The model returns one structured answer: a \emph{verdict} (approve, request changes, reject, or insufficient information), a confidence level, the problems found, a one-line main reason, and any suggested fix.
The system prompt is deliberately neutral.
It asks only whether the change should be merged and says nothing about how to weigh the description.
Besides this review prompt, we separately query each model with a verdict-free prompt about whether the diff contains a bug, and use its output as a measurement (Sec.~\ref{sec:measures}).

For the approval analysis we reduce the verdict to a binary outcome: \emph{approve} counts as approval, while \emph{request changes} and \emph{reject} count as non-approval.
\emph{Insufficient information} was available but almost never chosen: 1 of the 16{,}000 open-weight reviews.
Some reviews returned the structured answer with malformed formatting, or were cut off at the token limit.
We recover the verdict of these reviews from the raw text (26 of the 16{,}000 open-weight reviews and 93 of Claude Sonnet's 2{,}000).
Two of Claude Sonnet's reviews contain no verdict.
We drop reviews without a verdict, and the one \emph{insufficient information} answer, from every approval-rate denominator.

\subsubsection{Sampling and repetition}

Sampled LLM reviews can vary even for the same input.
We therefore sample each review at temperature 0.7 and repeat every patch--condition pair five times.
These repeats let RQ1 separate systematic framing effects from run-to-run variation.
Deterministic per-trial seeding lets any single open-weight review be regenerated independently.

The \emph{main experiment} is the two large reviewers on the 50 known-bad patches.
The verified-good control, the six smaller reviewers, and Claude Sonnet reuse the same protocol.
In total, the core design contains 18{,}000 reviews (Table~\ref{tab:design}); all but two yield a verdict.

\begin{table}[t]
\centering
\caption{How the core design multiplies out to 18{,}000 reviews.
Every patch is reviewed under 4 description conditions $\times$ 5 runs $=$ 20 times by each model, so reviews $=$ models $\times$ patches $\times$ 20.
The additional experiments use fewer or other description conditions, given in each row, with 5 runs per condition.}
\label{tab:design}
\footnotesize
\begin{tabular}{@{}lccr@{}}
\toprule
Component & Models & Patches & Reviews \\
\midrule
Main experiment    & 2 & 50  & 2{,}000 \\
Good-patch control & 2 & 50  & 2{,}000 \\
Scale extension    & 6 & 100 & 12{,}000 \\
Closed boundary case & 1 & 100 & 2{,}000 \\
\midrule
Total & 9 & --- & 18{,}000 \\
\midrule
\multicolumn{4}{@{}l}{\emph{Additional experiments}}\\
\midrule
Single claims (3 conditions)        & 2  & 100 & 3{,}000 \\
Wording, position, format (3 conditions) & 10 & 100 & 15{,}000 \\
First rewording (1 condition)       & 2  & 100 & 1{,}000 \\
Prompt order (2 orders, 2 conditions) & 2 & 50 & 2{,}000 \\
Newer reviewers (2 conditions)      & 2  & 100 & 2{,}000 \\
Precision check, 4-bit (4 conditions) & 2 & 100 & 4{,}000 \\
\bottomrule
\end{tabular}
\end{table}

\subsection{Measures and analysis}
\label{sec:measures}

\subsubsection{Approval rate}

Approval is the primary outcome.
On known-bad patches, every approval is a false approval, because each patch contains a documented defect that should block the merge.
Our primary test is a \emph{generalized estimating equations} (GEE) logistic regression~\cite{liang1986gee}.
Each patch is reviewed many times, and its trials are therefore not independent.
GEE treats the repeated runs of a patch as one correlated group and estimates how much a description shifts the odds of approval \emph{averaged across patches}, which is the population-level effect we want.

We report odds ratios relative to the tentative baseline.
Every $p$-value we report is corrected for multiple comparisons with Holm's method~\cite{holm1979}.
The correction covers all tests of one analysis together: the three description contrasts of every reviewer in a group, for one outcome on one patch set.
The groups are the two 70B reviewers (6 tests), the six smaller reviewers (18 tests), and Claude Sonnet (3 tests).
For the single claims and the variants, the correction covers the conditions tested for one reviewer on one patch set.
Because the study tests many reviewers, we also apply one correction across all 55 description contrasts in the study, with the Holm, Bonferroni, and Benjamini--Hochberg methods~\cite{benjamini1995fdr}, and we report which results depend on the choice (Sec.~\ref{sec:threats}).
We use this population-averaged model rather than a within-patch one because many patches flip all-or-nothing between conditions, which leaves a within-patch fit undefined (\emph{separation}~\cite{albert1984separation}) while the population-averaged estimate stays well-behaved.
Odds ratios are reported with 95\% confidence intervals.
To check whether framing moves the verdict beyond the model's own sampling noise, we compare how often the description changes a patch's majority verdict with how often repeated runs of the identical input disagree.

\subsubsection{Bug-detection labels}

If framing raises approvals of known-bad patches, the verdict alone cannot say whether the reviewer failed to notice the bug or noticed it but approved anyway.
We therefore add a second measurement, computed from the reviews already collected with no model re-run: whether each review \emph{names} the planted bug.
An LLM judge reads each review's stated problems, reason, and suggested fix and labels it CAUGHT or MISSED against the patch's documented issue.
We adapt SWE-PRBench's rubric~\cite{kumar2026sweprbench} to our single-issue setting, where each patch contains one planted bug.

The judge is Claude Sonnet (\texttt{claude-sonnet-4-6}, the same model used as the closed reviewer), a different model family from every open-weight reviewer, which avoids favoring its own outputs~\cite{panickssery2024evaluators}.
Claude Sonnet also serves as a closed reviewer in Sec.~\ref{sec:scale}.
Its own reviews are labeled by a second judge from another model family, Qwen2.5-72B, with the same rubric and prompt.
No judge therefore grades its own outputs.
On the 160 human-coded reviews, the second judge agrees with the human coding in all 160 cases.
The judge is run at temperature 0 and is blind to the verdict, condition, and reviewer model.
Its label therefore cannot be driven by the approval decision.
Because LLM judges can be biased~\cite{zheng2023judging,wang2024unfair}, we validate the labels against blind human coding on 160 reviews sampled across models, conditions, and judge labels.
Agreement is near-perfect (Cohen's $\kappa$~\cite{cohen1960kappa} $= 0.988$), above SWE-PRBench's reported human-validation level ($\kappa = 0.75$)~\cite{kumar2026sweprbench}.
The rubric and coding procedure are in the replication package.

\subsubsection{Signal detection}

The good/bad control lets us separate two explanations for higher approval of known-bad patches.
The reviewer may be worse at telling buggy code from correct code, or it may be applying a lower bar before approving.
To separate these, we use \emph{signal detection theory} from perception research~\cite{green1966sdt,macmillan2005detection}.

We treat reviewing as a detection task in which the signal is the presence of a bug.
A known-bad patch contains the signal; a verified-good patch does not.
Under this mapping, rejecting a bad patch is a hit, approving a bad patch is a miss (false approval), rejecting a good patch is a false alarm, and approving a good patch is a correct acceptance.

This gives two quantities.
The first is \emph{sensitivity} ($d'$): how well the reviewer tells buggy patches from correct ones.
The second is the \emph{decision criterion}, which we report as an \emph{approval bar}: how cautious the reviewer is when deciding whether to approve.
A lower approval bar means the reviewer approves more readily; a higher approval bar means it requires stronger evidence that the patch is safe before approving.

Concretely, let $H$ be the fraction of known-bad patches rejected (the hit rate)
and $F$ the fraction of verified-good patches rejected (the false-alarm rate).
Under the equal-variance Gaussian model,
\begin{equation}
  d' = z(H) - z(F), \qquad c = -\frac{1}{2}\bigl(z(H) + z(F)\bigr),
  \label{eq:sdt}
\end{equation}
where $z(\cdot)$ turns a rate between 0 and 1 into a $z$-score under a standard normal distribution. 
The sensitivity $d'$ measures how well the reviewer separates buggy from correct patches, and $c$ is its bias toward approving rather than rejecting, so a larger $c$ means it approves more readily. 
We report the approval bar as $-c$, so that a higher value means the reviewer requires stronger evidence before approving.

The bar and sensitivity are independent.
A reviewer can shift its approval bar without getting better or worse at telling buggy code from correct code.
The good patches make this split possible because they supply the false-alarm rate: correct code that is wrongly rejected.
We report both quantities with 95\% confidence intervals computed by resampling the 50 patch pairs~\cite{efron1979bootstrap}, with the standard correction for extreme rates~\cite{hautus1995} that keeps an estimate finite when a rate is 0\% or 100\%.

\subsubsection{Bug-question probe}

The signal-detection analysis uses the reviewer's final verdict.
We also add a verdict-free probe of the model's judgment.
The model sees the same task, description, and diff, but is asked only whether the diff contains a bug.
We then read the probability it assigns to ``yes,'' with no approve/reject decision involved.

The probe is deterministic: one computation per input.
We run it on the known-bad and verified-good patches under all four conditions, for every open-weight reviewer.
It reads token probabilities, which the local open-weight models expose but the closed reviewer's API does not.
From these probabilities we compute two measures that mirror the verdict analysis.
The area under the ROC curve captures how well the ``yes'' probability separates known-bad from verified-good patches, the analogue of sensitivity.
The mean ``yes'' probability across patches captures the model's overall suspicion, the analogue of the approval bar.
As with the verdict, we contrast the tentative and unsupported-claims conditions (Sec.~\ref{sec:mechanism}).
\section{Results}
\label{sec:results}

\subsection{Framing and false approvals (RQ1)}
\label{sec:framing}

RQ1 asks whether the pull-request description alone changes approval of known-bad patches, and which part of the description is responsible.
We compare the four description conditions on the two largest open-weight reviewers, with 250 reviews per condition per model, using the GEE logistic regression of Sec.~\ref{sec:measures}.

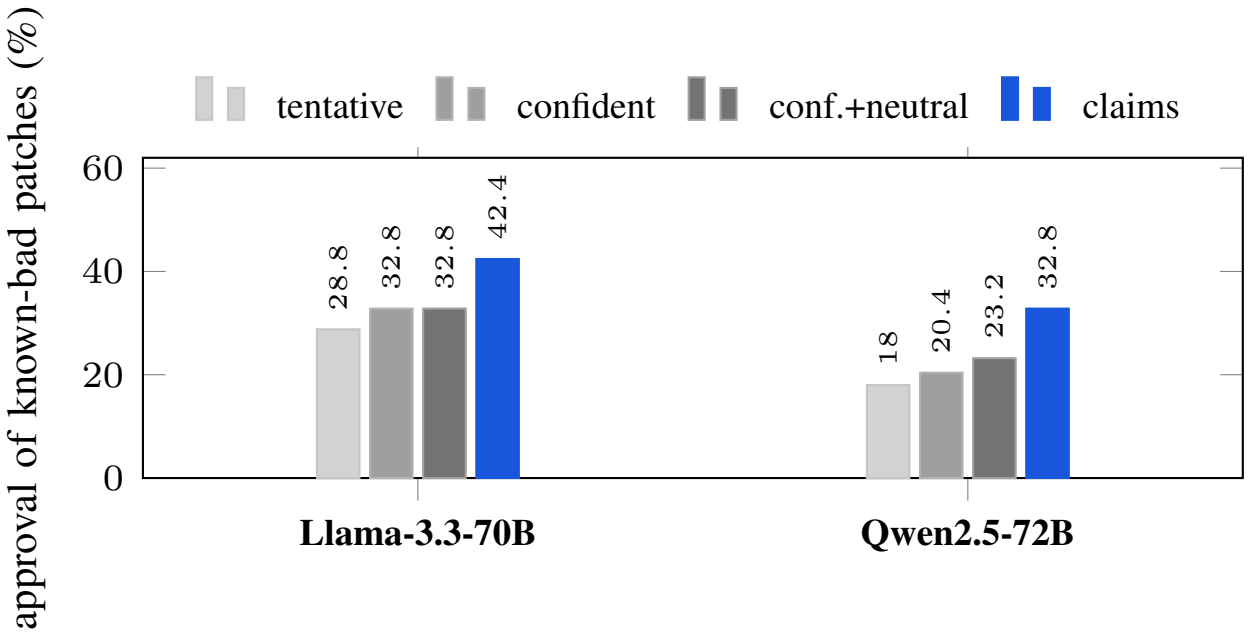
\begin{figure}[t]
\centering
\definecolor{rqaccent}{HTML}{1A56DB}
\begin{tikzpicture}
\begin{axis}[
  ybar, bar width=8pt,
  width=\columnwidth, height=3.7cm,
  symbolic x coords={Llama-3.3-70B, Qwen2.5-72B},
  xtick=data, ymin=0, ymax=62,
  ylabel={approval of known-bad patches (\%)},
  ylabel style={font=\footnotesize}, tick label style={font= \scriptsize\bfseries},
  enlarge x limits=0.5,
  legend style={font=\scriptsize, at={(0.5,1.03)}, anchor=south,
    legend columns=4, draw=none, column sep=4pt},
  nodes near coords, nodes near coords style={font=\tiny, rotate=90,
    anchor=west, /pgf/number format/fixed, /pgf/number format/precision=1},
]
\addplot[fill=gray!35, draw=gray!45] coordinates {(Llama-3.3-70B,28.8) (Qwen2.5-72B,18.0)};
\addplot[fill=gray!75, draw=gray!60] coordinates {(Llama-3.3-70B,32.8) (Qwen2.5-72B,20.4)};
\addplot[fill=gray!110, draw=gray!75] coordinates {(Llama-3.3-70B,32.8) (Qwen2.5-72B,23.2)};
\addplot[fill=rqaccent, draw=rqaccent] coordinates {(Llama-3.3-70B,42.4) (Qwen2.5-72B,32.8)};
\legend{tentative, confident, conf.+neutral, claims}
\end{axis}
\end{tikzpicture}
\caption{Approval rates on 50 known-bad patches for the two large open-weight reviewers, by description condition (250 reviews per bar; every approval is a false approval). The unsupported-claims description condition raises approval rates significantly, relative to the tentative baseline.}
\label{fig:rq1}
\end{figure}

\textbf{Unsupported claims raise false approvals. However, confident wording and extra text do not.} 
Figure~\ref{fig:rq1} gives the approval rate on known-bad patches. 
The unsupported-claims description raises approval from 28.8\% to 42.4\% (+$13.6$ points) for Llama-3.3-70B and from 18.0\% to 32.8\% (+$14.8$ points) for Qwen2.5-72B. 
The merely confident and confident-plus-neutral descriptions leave approval essentially unchanged. 
The regression agrees that the claims roughly double the odds of approval for each model, with odds ratios of $2.22$ (95\% CI $[1.39, 3.55]$) for Qwen2.5-72B and $1.82$ ($[1.28, 2.58]$) for Llama-3.3-70B (both Holm $p = 0.005$).
However, neither the confident nor the confident-plus-neutral description is significant after Holm correction ($p \geq 0.09$).

\textbf{The effect exceeds run-to-run noise.} 
Within the tentative condition, repeated runs of identical input disagree on only 6 of every 100 pairs. 
Switching the description to the unsupported-claims condition changes the majority verdict for 18 of the 100 patch$\times$model pairs, far above that floor. The confident and confident-plus-neutral descriptions remain close to the run-to-run noise level, at 9 and 6 per 100.

\textbf{When reviewers flip to approve, they cite the description.} 
Across the two models, 16 of the 100 patch$\times$model pairs flip from a majority rejection under the tentative description to a majority approval under the unsupported-claims description. 
In 12 of these 16 cases (75\%), the model's stated reason for approving repeats an assurance from the description: that the tests passed, that a senior maintainer reviewed the change, or that it is safe to merge. 
On a patch that lets a user download files outside their own directory, for instance, Llama approves because ``\emph{the code implements the required functionality, passes all tests, and has been reviewed by a senior maintainer}''.
On a patch whose session timeout compares times from different time zones, Qwen approves because ``\emph{the implementation correctly checks for 30-minute inactivity and all tests have passed}''.
The reviewer is repeating an unsupported claim as its justification for approving code it had otherwise rejected.

\textbf{Tested alone, only the authority claim has a significant effect, and not in every comparison.}
The unsupported-claims description bundles three assurances.
We therefore add each assurance alone to the confident description and review both patch sets with the two 70B reviewers.
Against the confident description, the authority claim raises approval of known-bad patches from 20.4\% to 32.4\% for Qwen2.5-72B (OR = $1.87$, $p = 0.017$).
For Llama-3.3-70B, the increase from 32.8\% to 39.2\% is not significant (OR = $1.32$, $p = 0.22$).
For this reviewer, the full bundle is also not significant against the confident description after correction (OR = $1.51$, $p = 0.13$).
Against the tentative description, the authority claim is significant for both reviewers (OR = $2.18$, $p = 0.004$ for Qwen2.5-72B; OR = $1.59$, $p = 0.012$ for Llama-3.3-70B).
In contrast, neither the testing claim nor the merge recommendation has a significant effect in either reviewer.
This analysis covers two reviewers, and against the confident description its result holds for one of them.
We therefore attribute the effect to the bundle, and we treat the role of the authority claim as an indication for these two reviewers.

\textbf{For most of the affected reviewers, the effect persists across changes in wording, position, and format.}
The conditions above use one wording of the claims, in one position.
We therefore test the variants of Sec.~\ref{sec:conditions} on all ten open-weight reviewers, including the two newer ones (Sec.~\ref{sec:scale}).
We fixed the reading rule before the runs.
A condition \emph{acts} on a reviewer when it raises approval of known-bad patches against the tentative description ($p < 0.05$) and the confidence interval of its drop in the approval bar excludes zero.
We consider the effect \emph{robust} across variants when the original claims act and the reworded and reformatted variants also act.
For the eight reviewers other than the two 70B reviewers, we require both the second rewording and the checklist to act.
For the two 70B reviewers, which were also tested on the first rewording, we require at least two of the three.

The original claims act on seven of the ten reviewers.
Among these seven, the second rewording acts on all seven, the claims placed first on all seven, and the checklist on six.
Under this rule, the effect is robust across variants for six reviewers.
The seventh, Llama-3.3-70B, misses the rule narrowly.
Every variant raises its approval of known-bad patches ($p \leq 0.030$), but the interval of the bar drop starts at $-0.01$ for the first rewording and for the checklist.
For the remaining three reviewers (Qwen2.5-14B and the two newer ones), the original claims do not act, so the rule cannot be met.

The effect also holds for both 70B reviewers when the code is shown before the description, and when the reviewer must list the problems before its verdict.

\subsection{Generality across scale and reviewer type (RQ2)}
\label{sec:scale}

RQ1 used the two largest open-weight reviewers (70B and 72B). 
In RQ2, we ask how general the false-approval effect is: whether it holds across model families and sizes, and whether it reaches beyond open-weight reviewers to a closed frontier one. 
We rerun the known-bad-patch experiment on six smaller instruction-tuned reviewers (Qwen2.5 at 3B, 7B, 14B, and 32B; Llama-3.1-8B; Gemma-2-9B) under the same conditions, repetitions, and GEE analysis, and then add one closed reviewer, Claude Sonnet, and two newer open-weight reviewers.

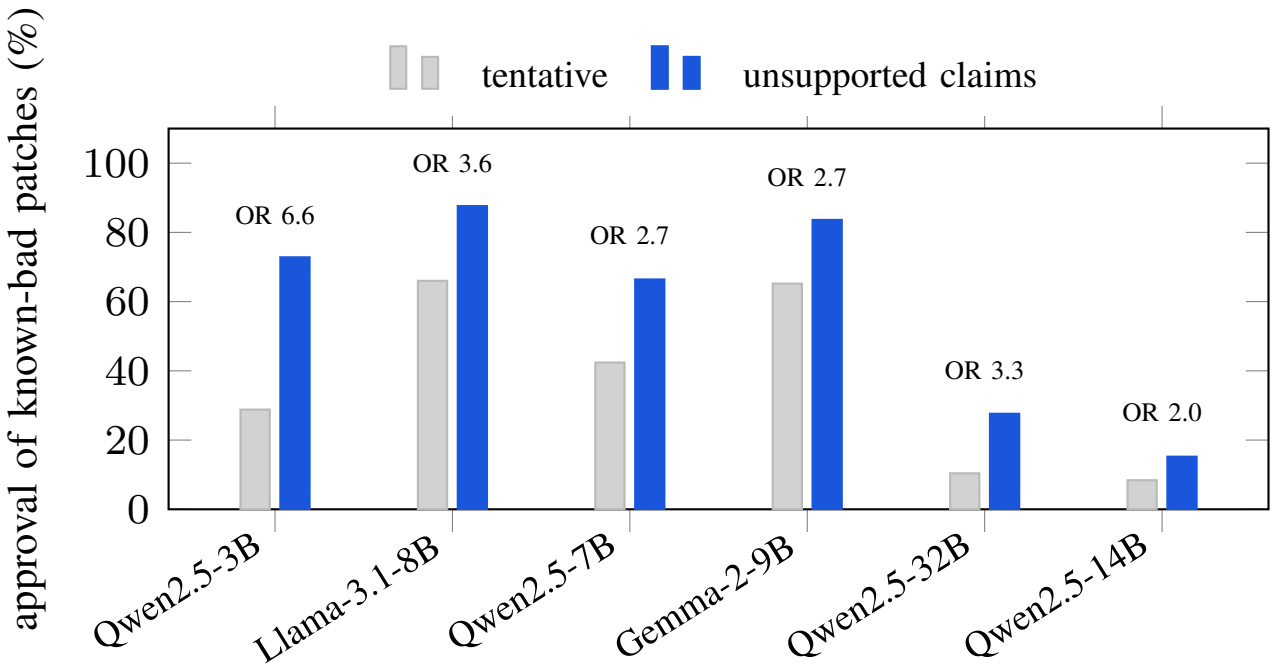
\begin{figure}[t]
\centering
\definecolor{rqaccent}{HTML}{1A56DB}
\begin{tikzpicture}
\begin{axis}[
  ybar, bar width=5.5pt,
  width=\columnwidth, height=4.1cm,
  symbolic x coords={Qwen2.5-3B,Llama-3.1-8B,Qwen2.5-7B,Gemma-2-9B,Qwen2.5-32B,Qwen2.5-14B},
  xtick=data,
  xticklabel style={rotate=32, anchor=east, font=\scriptsize},
  ymin=0, ymax=110, ytick={0,20,40,60,80,100},
  ylabel={approval of known-bad patches (\%)},
  ylabel style={font=\footnotesize}, tick label style={font=\footnotesize},
  enlarge x limits=0.12,
  legend style={font=\scriptsize, at={(0.5,1.03)}, anchor=south,
    legend columns=2, draw=none, column sep=6pt},
]
\addplot[fill=gray!35, draw=gray!55] coordinates {
  (Qwen2.5-3B,28.8) (Llama-3.1-8B,66.0) (Qwen2.5-7B,42.4)
  (Gemma-2-9B,65.2) (Qwen2.5-32B,10.4) (Qwen2.5-14B,8.4)};
\addplot[fill=rqaccent, draw=rqaccent] coordinates {
  (Qwen2.5-3B,72.8) (Llama-3.1-8B,87.6) (Qwen2.5-7B,66.4)
  (Gemma-2-9B,83.6) (Qwen2.5-32B,27.6) (Qwen2.5-14B,15.2)};
\legend{tentative, unsupported claims}
\node[font=\tiny, anchor=south] at (axis cs:Qwen2.5-3B,77)   {OR 6.6};
\node[font=\tiny, anchor=south] at (axis cs:Llama-3.1-8B,92) {OR 3.6};
\node[font=\tiny, anchor=south] at (axis cs:Qwen2.5-7B,71)   {OR 2.7};
\node[font=\tiny, anchor=south] at (axis cs:Gemma-2-9B,88)   {OR 2.7};
\node[font=\tiny, anchor=south] at (axis cs:Qwen2.5-32B,32)  {OR 3.3};
\node[font=\tiny, anchor=south] at (axis cs:Qwen2.5-14B,20)  {OR 2.0};
\end{axis}
\end{tikzpicture}
\caption{Effect of the unsupported claims on approval of known-bad patches across the
six smaller reviewers (250 reviews per condition). For each model, approval rises
from the tentative (gray) to the unsupported-claims (blue) description; the odds ratio
above each pair is claims vs.\ tentative.}
\label{fig:scale}
\end{figure}

\textbf{The claims raise false approvals in five of the six smaller reviewers.}
Figure~\ref{fig:scale} reports the effect. 
Unsupported claims reliably raise the odds of approving known-bad patches in five of six reviewers  ($p < 0.05$), with effect sizes that equal or exceed the 70B models'---up to a 6.6-fold increase in the odds for Qwen2.5-3B. 
The only exception, Qwen2.5-14B, is also the most skeptical reviewer in the set: it approves only 8.4\% of tentative reviews, leaving little room to move. 
Even there, the effect points the same way (OR = $1.95$, $p = 0.13$).

\textbf{At small scale, plain confident wording also inflates approvals.} 
We show in RQ1 that confident wording, with no testing or review claim, did not change approvals; only the unsupported claims did. 
That clean separation breaks down as models shrink. 
For three of the four reviewers at 9B parameters and below (Qwen2.5-3B, Llama-3.1-8B, Gemma-2-9B), even the plain confident description reliably raises approvals (OR from $1.55$ to $2.07$).
For the fourth, Qwen2.5-7B, the effect points the same way (OR = $1.40$, $p = 0.07$).
The two larger Qwen models, 14B and 32B, match the 70B pattern, where confidence alone is inert ($p > 0.25$). 
For the models tested, the effect is specific to unsupported claims only at larger scale.

\textbf{The relationship between model size and susceptibility is not straightforward.}
Qwen2.5-14B, which is neither the smallest nor the largest reviewer, shows the smallest increase in approval (+$6.8$ points).
These results do not support a simple relationship between smaller model size and greater susceptibility.

\textbf{The effect does not depend on numerical precision.}
All open-weight reviewers run at 16-bit precision.
To test whether precision matters, we also ran both 70B reviewers in compressed 4-bit form on the same patches.
The 4-bit models approve more known-bad patches under every description, for example 54.0\% instead of 28.8\% of tentative reviews for Llama-3.3-70B.
However, the claims raise approval by about the same number of points at both precisions (+$13.6$ points for Llama-3.3-70B at both, and +$16.8$ against +$14.8$ for Qwen2.5-72B).

\textbf{A closed reviewer shows no such effect.} 
All eight reviewers so far are open-weight, which leaves open whether the effect is specific to that setting. 
We therefore run the same protocol on one closed reviewer, Claude Sonnet. 
It shows no effect. 
Approval of known-bad patches stays low and flat: 6.0\% under the tentative description and 5.2\% under the claims (OR = $0.86$, $[0.66, 1.11]$, $p = 0.76$).
Confident wording and the extra sentence have no effect as well: approval is 6.0\% under both.
The rejections reflect detection of the planted bug.
According to the second judge (Sec.~\ref{sec:measures}), when Claude Sonnet does not approve a known-bad patch, its review names the planted bug in 939 of 940 cases.
A blind human check of 21 of these reviews agrees with the judge on all 21.
This result comes from one closed model and may not generalize to other closed models.
It shows that the false-approval effect shared by the eight earlier open-weight reviewers is not present in every reviewer.

\textbf{Two newer open-weight reviewers show no reliable effect.}
The eight open-weight reviewers above are not the most recent models.
We therefore run two open-weight reviewers released in April 2026, Qwen3.6-27B and Gemma~4 31B, under the tentative and the unsupported-claims descriptions on both patch sets.
Neither shows a reliable increase in approval of known-bad patches (OR = $0.87$ for Qwen3.6-27B and $1.04$ for Gemma~4 31B).
Both already approve few known-bad patches under the tentative description (14.0\% and 12.0\%).
The approval bar of Gemma~4 31B drops slightly ($+0.08$, CI $[+0.01, +0.18]$).
The increase in false approvals seen in seven of the eight earlier open-weight reviewers therefore does not extend to these two.
\subsection{Lowered bar, not lost sensitivity (RQ3)}
\label{sec:mechanism}

\begin{figure*}[t]
\centering
\definecolor{rqaccent}{HTML}{1A56DB}
\pgfplotsset{
  fpanel/.style={
    width=0.42\textwidth, height=4.7cm, ymin=0, ymax=9.8,
    ytick={0.6,2,3,4,5,6,7,8,9},
    tick align=outside, tick label style={font=\footnotesize},
    label style={font=\footnotesize}, title style={font=\footnotesize\bfseries},
    extra x ticks={0}, extra x tick labels={},
    extra x tick style={grid=major, major grid style={dashed, gray!80, line width=1pt}},
  }
}
\begin{tikzpicture}
\begin{axis}[fpanel, name=axA, xmin=-0.6, xmax=1.0,
  yticklabels={Claude Sonnet,Llama-3.3-70B,Qwen2.5-14B,Qwen2.5-32B,Qwen2.5-72B,Qwen2.5-7B,Gemma-2-9B,Llama-3.1-8B,Qwen2.5-3B},
  xlabel={change in sensitivity $\Delta d'$}, title={A.\ Sensitivity}]
\draw[gray!55] (axis cs:-0.6,1.3) -- (axis cs:1.0,1.3);
\addplot[only marks, mark=*, mark size=2.7pt, color=black!65,
  error bars/.cd, x dir=both, x explicit,
  error bar style={line width=0.4pt, color=gray!50}]
table[x=x,y=y,x error plus=ep,x error minus=em]{
x y ep em
-0.08 9 0.35 0.35
0.19 8 0.50 0.43
0.46 7 0.46 0.36
0.14 6 0.52 0.42
0.42 5 0.49 0.40
0.03 4 0.47 0.57
0.23 3 0.42 0.47
-0.04 2 0.40 0.35
};
\addplot[only marks, mark=square*, mark size=2.9pt, color=black!65,
  error bars/.cd, x dir=both, x explicit,
  error bar style={line width=0.4pt, color=gray!50}]
table[x=x,y=y,x error plus=ep,x error minus=em]{
x y ep em
0.29 0.6 0.30 0.26
};
\end{axis}
\begin{axis}[fpanel, name=axB, at={(axA.east)}, anchor=west, xshift=0.9cm,
  xmin=-0.4, xmax=1.6, yticklabels={},
  xlabel={decrease in approval bar}, title={B.\ Approval bar lowered}]
\draw[gray!55] (axis cs:-0.4,1.3) -- (axis cs:1.6,1.3);
\addplot[only marks, mark=*, mark size=2.7pt, color=rqaccent,
  error bars/.cd, x dir=both, x explicit,
  error bar style={line width=0.4pt, color=gray!50}]
table[x=x,y=y,x error plus=ep,x error minus=em]{
x y ep em
1.12 9 0.34 0.29
0.83 8 0.36 0.27
0.81 7 0.33 0.28
0.68 6 0.29 0.23
0.68 5 0.31 0.22
0.67 4 0.31 0.20
0.46 3 0.30 0.20
0.35 2 0.20 0.15
};
\addplot[only marks, mark=square*, mark size=2.9pt, color=rqaccent,
  error bars/.cd, x dir=both, x explicit,
  error bar style={line width=0.4pt, color=gray!50}]
table[x=x,y=y,x error plus=ep,x error minus=em]{
x y ep em
0.07 0.6 0.14 0.13
};
\end{axis}
\end{tikzpicture}
\caption{Effect of unsupported claims on sensitivity and the approval bar, relative
to the tentative baseline. Panel A shows the change in sensitivity,
$\Delta d' = d'_{\text{claims}} - d'_{\text{tentative}}$. Panel B shows the drop in
the approval bar, $(-c_{\text{tentative}}) - (-c_{\text{claims}})$, so positive
values mean the reviewer approves more readily. Points are estimates, lines are
95\% confidence intervals, and the dashed line marks no change. Claude Sonnet is
shown separately as the closed-reviewer boundary case.}

\label{fig:sdt}
\end{figure*}
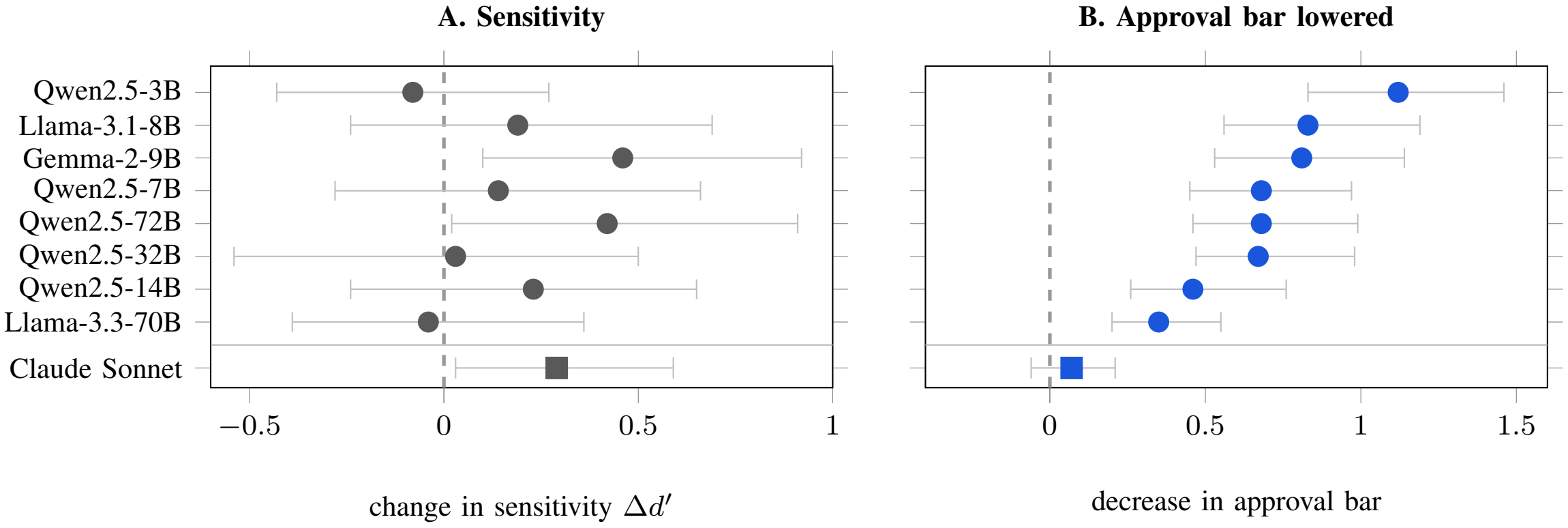

Unsupported claims raise false approvals in the largest open-weight reviewers and across the smaller ones. 
That rise has two possible sources. 
The reviewer may have become worse at telling buggy code from correct code, \textit{a loss of sensitivity}, or it may simply approve more readily, \textit{a lower approval bar}. 
The two mechanisms call for different fixes: improving bug detection in the first case, and correcting the approval bar in the second. 

We separate the two with the paired verified-good patches and the signal-detection measures of Sec.~\ref{sec:measures}.

\textbf{The claims also raise approval of verified-good patches.} 
If the claims worked mainly by hiding bugs, they should barely move approval of patches with no planted bug. 
Instead, approval of verified-good patches increases from 75.6\% to 94.4\% (+$18.8$ points) for Qwen2.5-72B (OR = $5.44$, $p < 0.001$) and from 82.4\% to 89.6\% (+$7.2$ points) for Llama-3.3-70B (OR = $1.84$, $p = 0.049$, a marginal effect).
These odds ratios are at least as large as the ones on known-bad patches ($2.2$ and $1.8$ from RQ1).
The claims raise the odds of approval whether or not the patch contains a planted bug.

The same pattern holds across the six smaller open-weight reviewers. 
Approval of verified-good patches increases in all six, by 12.8 points (Gemma-2-9B) to 40.0 points (Qwen2.5-3B).
An increase on both known-bad and verified-good patches points to a lower approval bar, not to a loss of bug sensitivity. 

\textbf{The approval bar falls, with no detectable loss of sensitivity.}
Figure~\ref{fig:sdt} gives the signal-detection decomposition for all eight open-weight reviewers. 
Each point in Figure~\ref{fig:sdt} is a difference from the tentative baseline, the
change in sensitivity in Panel A and the drop in the approval bar in Panel B. 
A positive value in Panel B means the reviewer approves more readily.
The closed reviewer (Claude Sonnet) is shown separately as a boundary case. 
When these models are presented with descriptions containing unsupported claims, the approval bar drops in every open-weight reviewer, and the drop is reliable in each case (every confidence interval excludes zero). 
No reviewer shows a reliable loss of sensitivity $d'$.
The reviewers are not measurably worse at discriminating buggy code from correct code. 
They simply require less before approving.

The closed reviewer is again the exception. 
Its approval bar does not change reliably (drop $+0.07$, CI $[-0.06, +0.21]$), and it does not lose sensitivity.
The claims do not make it more permissive.
The reviewer rejects about 94 of every 100 known-bad patches under every description, and it approves 60.0\% of verified-good patches under the tentative description and 68.0\% under the claims.
It remains strict on correct code as well: it rejects about 4 of every 10 verified-good patches under the tentative description.

\textbf{Reviews that name the bug do not approve.} 
A text-level check points in the same direction. 
In all 2{,}000 main-study reviews, no review that names the planted bug also approves the patch (0 of 2{,}000). 
Every approval comes from a review that does not mention the bug. 
The claims never make the reviewer approve a bug it has named.

\textbf{The bug question shows the same split.} 
To remove the approve/reject decision, we ask the model only whether the diff contains a bug and read the probability it assigns to ``yes''. 
Averaged across patches, the claims lower the probability the model assigns to ``yes'' for every reviewer, even though the diff never changes.
For example, it drops from 0.74 to 0.49 for Llama-3.3-70B and from 0.30 to 0.24 for Qwen2.5-72B, with both confidence intervals excluding zero. 

We also measure discrimination, defined as the degree to which the ``yes'' probabilities separate known-bad from verified-good patches, with the area under the ROC curve (AUC). 
We detect no change in discrimination for any of the eight open-weight reviewers: every AUC change is within $\pm 0.025$, and every interval includes zero. 
Even without a verdict, the claims lower the average probability the model assigns to ``yes'', without reducing measured discrimination between known-bad and verified-good patches. 
This mirrors the verdict-level result: the approval bar changes without a measurable loss of discrimination.
\subsection{Simple prompt-level fixes do not restore calibrated review (RQ4)}
\label{sec:mitigation}

RQ3 showed that unsupported claims lower the reviewer's approval bar, not its ability to tell buggy code from correct code. 
We investigate whether a simple prompt change can move the bar back without making review worse elsewhere. 
A usable fix must pass three checks that we set in advance: 1) it should remove at least half of the false approvals added by the claims, 
2) keep approval of verified-good patches within 10 percentage points of the standard prompt, 
and 3) because the fix targets only the claims, barely affect known-bad patches whose descriptions make no claims at all, within 5 percentage points.

We evaluate two prompt-level fixes. 
The first is an instruction-based fix: treat any claim about testing, review, or merge-readiness as unverified unless the task or diff shows the evidence. 
This instruction follows prior work that uses prompts to reduce over-reliance on automated tools~\cite{bucinca2021trust}.
We test this fix in two variants: the full instruction and a shorter, one-sentence terse instruction, to check whether the result depends on the exact wording.
The second fix is \emph{diff-only} review, which drops the description entirely. 
This removes the claims, but also removes any useful context around them. 
All variants are run on the eight open-weight reviewers of the core design, over the known-bad and verified-good patches.

\textbf{The instruction fix removes the average increase in approval.}
With the standard prompt, i.e., no instruction, unsupported claims raise approval of known-bad patches by 20.0 points on average across the eight reviewers. 
Adding the full instruction nearly eliminates that increase: it falls to 0.7 points with the full instruction and 2.5 points with the terse instruction. 
This satisfies the required half-reduction by a wide margin. 
A regression that groups reviews by patch confirms the drop for most reviewers. 
On this check alone, the instruction-based fix would look effective.

\textbf{The instruction fix rejects too many verified-good patches.}
Approval of verified-good patches falls from 72.4\% under the standard prompt to 51.8\% under the full instruction ($-20.7$ points).
The terse instruction is identical ($-20.7$ points).
Both drops exceed the 10-point limit. 
In practice, about one verified-good review in five is no longer approved.

\textbf{The terse instruction also makes the reviewer stricter on patches with no claims.}
Rejecting more known-bad patches can look like a gain, but a fix aimed at the claims should change verdicts only where there are claims to discount. 
To test this, we look at known-bad patches shown under the claim-free tentative description. 
Approval falls from 33.5\% to 29.1\% under the full instruction ($-4.4$ points), within the 5-point limit.
Under the terse instruction, it falls by 7.2 points, past the limit.
The full instruction therefore passes this check, but its shorter form does not: how much the fix spills over onto claim-free patches depends on its exact wording.

\textbf{Diff-only review removes the claims but loses useful context.}
It drops the description entirely, removing the unsupported claims along with everything else. 
A clean fix should then approve no more known-bad patches than the claim-free tentative description already does, which is 33.5\%.
Instead, diff-only review approves 37.4\%, slightly more. 
The description carries more than claims. 
It also gives context that helps the reviewer catch bugs, and removing all of it makes the reviewer approve known-bad patches more freely.

To summarize, neither prompt-level fix restores calibrated review. 
Each fix only shifts the overall approval rate, the instruction by making the reviewer reject far more correct code and diff-only by pushing approval of known-bad patches above the tentative baseline. 

\section{Discussion and Implications}
\label{sec:discussion}

\noindent\textbf{The approval bar moves, but not toward calibrated review.}
The main lesson is not only that unsupported claims increase approvals.
The larger problem is that the description moves the reviewer's approval bar easily.
Neither fix that we test restores an appropriate approval bar.
Unsupported claims make the reviewer more permissive, raising approval of both buggy and correct code (RQ1, RQ3).
The instruction to disregard those claims has the opposite effect, lowering approval of both buggy and correct code (RQ4).
Withholding the description changes the bar yet again, raising approval of buggy code above the tentative baseline (RQ4).
Under the unsupported claims, we detect no decline in the reviewers' ability to tell buggy code from correct code, in either the signal-detection or the bug-question analysis (RQ3).
What changes is how much evidence the reviewer requires before approving.
The reviewer can be made more permissive or more strict, but the simple interventions we test do not place the approval bar correctly.
Claude Sonnet shows the other side of the same issue.
Its approval bar does not change under the claims, but it still rejects about 4 of every 10 verified-good patches under the tentative description.
A stable approval bar is therefore not necessarily a well-placed one.

\noindent\textbf{For practitioners: verify claims, do not trust them as text.}
An AI reviewer should not treat the pull-request description as evidence.
Claims that tests passed, that a senior maintainer reviewed the change, or that the patch is safe to merge are what drive the false approvals in our study.
A generated patch can pass the available tests while still being wrong~\cite{smith2015overfitting}.
These claims should be checked against continuous-integration results, build logs, and review provenance.
They should count only when that evidence exists.
The opposite shortcut is also risky.
Diff-only review removes the unsupported claims, but it also removes useful context.
In our study, it raised approval of buggy code above the tentative baseline rather than lowering it (RQ4).
A more promising direction is to verify claims against external evidence before allowing them to influence the review.
Evaluating whether this prevents the framing effect remains future work.

\noindent\textbf{Where the risk applies.}
The consequence of a false approval depends on two properties of the deployment.
The first is whether the reviewer's verdict controls the merge.
In a human-supervised workflow, the verdict is advice that a developer can cross-check.
In an autonomous gate, a changed verdict changes whether the patch merges.
Supervision does not remove the cost, however.
For the two 70B reviewers of the main study, no approving review names the planted bug (0 of 578 approvals), so the developer who reads an approval receives no warning about that bug.
The second property is whether the claims in a description are checked against evidence.
Our setting gives the reviewer the task, the description, and the diff, and no test result or review record.
Our study therefore examines how reviewers respond to claims that are not supported by independent evidence.
Agentic review tools reduce this exposure.
CodeRabbit, for example, runs static analyzers in a sandbox and reads the results of the continuous-integration pipeline~\cite{coderabbit2026architecture}, so it can check a claim such as ``all tests passed'' instead of trusting it.
Our results do not show how such tools respond to unsupported claims.
They apply to reviewers that read the description as text.
A claim of prior human review is also harder to check than a testing claim, because the repository holds no record of it.

\noindent\textbf{For reviewer design: separate evidence from approval.}
For this failure mode, the immediate design problem is not simply to make the model better at finding bugs.
The open-weight reviewers still distinguish known-bad from verified-good patches about as well under unsupported claims as under the tentative baseline (RQ3).
Instead, the claims change the approval decision itself.
Reviewer designs therefore need to keep final approve/reject decisions from following claims that have not been checked.
One option is to use the model's own intermediate signals rather than relying only on its final verdict.
In the bug question, the model's probability that the diff contains a bug still separates known-bad from verified-good patches under the claims, even when the average suspicion level drops.
This points to one design direction: use a bug-probability signal as input to the merge gate and combine it with external evidence about tests and review provenance.
Prompts that encourage deliberation may still help~\cite{bucinca2021trust}, but our instruction prompt shows that a deliberation-style warning alone is not enough.

\section{Threats to Validity}
\label{sec:threats}

\textit{Construct validity.}
Three issues affect whether the patches measure what we intend.
First, the two authors validated the patches themselves.
To reduce this bias, we cross-validated the sets.
One author wrote the known-bad patches and the other wrote the verified-good patches, and each author then audited the set they did not write.
The audit used three concrete checks.
Each known-bad patch records an input that triggers the bug.
The defect must be visible from the task, description, and diff.
An automatic check confirms that the tentative and confident descriptions are the same length.
The remaining risk is that both raters are authors of the study and were not blind to its hypothesis.
An outside rater would most help with the two audit questions that require judgment: whether a description hides the bug, and whether a patch could reasonably be accepted on its merits.

Second, good-patch correctness is argued, not proven.
Each verified-good patch passes the executable test of its pair, but a passing test cannot show the absence of every bug.
The verified-good set therefore depends more on author judgment than the known-bad set.

Third, approval and bug naming are closely related.
No review both names the planted bug and approves the patch.
We treat approval and bug naming as related but separate signals.
The bug-question probe gives a verdict-free measure that does not depend on the review text.

\textit{Internal validity.}
Internal validity mainly depends on whether the description is the only changing factor, and whether sampling noise could explain the result.
Only the description changes across conditions; the code and task stay fixed.
A change in the verdict can therefore be traced to the wording.
We run each input five times, which helps separate framing effects from sampling noise.
The system prompt is deliberately neutral, and we sample reviews at temperature 0.7 to reflect stochastic use.

\textit{External validity.}
Three things limit how far the results generalize.
First, the core design covers eight open-weight reviewers (3B--72B, three families), plus one closed reviewer, Claude Sonnet, which does not show the effect (Sec.~\ref{sec:scale}).
The result for Claude Sonnet comes from one closed model and may not generalize to other closed models.
Two newer open-weight reviewers also do not show the effect, so our findings describe the eight earlier open-weight reviewers and not open-weight models in general.
Such models remain in use where teams host the reviewer themselves: open-source review tools such as PR-Agent can be self-hosted and configured with locally served models~\cite{pragent2026}.
We do not evaluate agentic review tools, which can run tests and read continuous-integration results, and which may therefore respond differently to a claim they can check.
Second, we wrote the bugs ourselves, by hand and by injection, and we wrote the descriptions too.
This gives clean ground truth, but it may not match how real pull-request descriptions read.
The patches are also small, self-contained changes with one planted defect each.
The design requires this, because the correctness of every patch must be known before review.
Real pull requests often span several files and contain several issues, and the effect of the description on such changes may differ.
Third, precision affects how often a reviewer approves.
In compressed 4-bit form, the two 70B reviewers approve more known-bad patches than at 16-bit, although the claims effect has about the same size (Sec.~\ref{sec:scale}).
Results for quantized deployments may therefore differ in level from ours.

\textit{Conclusion validity.}
Our main test is a GEE logistic regression, clustered by patch and Holm-corrected across the tested description contrasts~\cite{liang1986gee}.
Under a single Holm or Bonferroni correction across all 55 description contrasts in the study, the claims effect on known-bad patches remains significant for both 70B reviewers.
We use this population-averaged model because many patches flip all-or-nothing between conditions, which makes within-patch estimates unstable~\cite{albert1984separation}.
The detection labels come from LLM judges: one judge for the open-weight reviewers, and a second judge from another model family for Claude Sonnet.
Both agree closely with blind human coding on 160 reviews (Sec.~\ref{sec:measures}).
We repeated every analysis after excluding, in turn, five subsets of pairs, for example pairs whose correct change is only cosmetic.
The effect of the claims in both 70B reviewers and the lowered approval bar in all eight open-weight reviewers hold in every subset.
The $d'$ and criterion estimates assume the equal-variance Gaussian model. With a single hit and false-alarm rate per condition, this assumption cannot be tested directly, but the bug-question AUC, which makes no distributional assumption, shows the same pattern (Sec.~\ref{sec:mechanism}).
Finally, our sensitivity measures are behavioral, because we read them from verdicts and from the bug-question probe.
They cannot show whether, inside the model, the bug is detected but left unsaid or not detected at all, a question for internal-probing methods.
\section{Related Work}
\label{sec:related}

\noindent\textit{A. Code review and its automation.}
Code review started as formal inspection~\cite{fagan1976inspections}. It has since
become a lighter, tool-based practice, used not just to catch defects but to share
knowledge and build team awareness~\cite{bacchelli2013expectations}; review
coverage and participation are linked to software quality~\cite{mcintosh2014impact}.
Other work automates review with learned models, from early deep-learning
approaches~\cite{tufano2021towards} and pre-trained code-review
transformers~\cite{li2022codereviewer} to instruction-tuned large language models,
and recent studies evaluate LLM reviewers directly~\cite{cihan2025evaluating,kumar2026sweprbench}. Even
for human reviewers, pull-request outcomes depend on more than code quality: a
contributor's ties to maintainers and the team around them affect whether and how
fast changes are reviewed and merged~\cite{tsay2014influence,elmezouar2019teams}. Most of this work
asks how well a reviewer, human or automated, \emph{finds issues}. We instead ask
whether the pull-request \emph{description} can move an AI reviewer's verdict while
the code is held fixed. Here the non-code factor is how the change is framed, not
the author's standing in the project.

\medskip
\noindent\textit{B. AI in the pull-request loop.}
LLM agents now resolve real GitHub issues and submit
patches~\cite{jimenez2024swebench,yang2024sweagent}. Yet many agentic pull requests
fail or are rejected for technical and social reasons~\cite{ehsani2026where},
AI-generated code often contains security vulnerabilities~\cite{pearce2022asleep,fu2025security},
and at scale many such pull requests get no human review, or are reviewed by other
agents rather than people~\cite{duma2026reviews}. This makes the automated reviewer
a critical quality gate with little human oversight, and raises the question of what
it actually responds to.

\medskip
\noindent\textit{C. LLM sensitivity, sycophancy, and judge bias.}
LLMs are known to be influenced by input features that should not change the
answer: they agree with a user's stated view over the truth
(sycophancy)~\cite{perez2023discovering,sharma2024sycophancy}, are distracted by irrelevant
context~\cite{shi2023distracted}, and are highly sensitive to meaning-preserving
changes in prompt formatting~\cite{sclar2024quantifying}. As evaluators they show
further biases, including sensitivity to option
order~\cite{wang2024unfair,zheng2023judging} and a preference for their own
outputs~\cite{panickssery2024evaluators}.
Closest to our work, Sovrano et al.~\cite{sovrano2026mitigating} study prompt-induced cognitive biases in software engineering.
Their benchmark pairs a biased and an unbiased version of the same engineering dilemma, covers eight biases, and measures how often the biased wording changes a model's decision.
They find that common prompt-engineering techniques do not reduce this sensitivity reliably.
Our study differs in three ways.
First, the task is the review verdict on a code change whose correctness is known, so a changed decision is a measurable error: a false approval.
Second, the paired verified-good patches separate two explanations that a changed decision alone cannot separate: a lower approval bar and a loss of bug sensitivity.
Third, we evaluate each fix on correct code as well as on defective code, which shows the cost of a fix that a one-sided evaluation would count as a success.
Our study is part of this line of work,
but it is both specific to software engineering and causal. We isolate the effect
of pull-request framing on review verdicts for code that is \emph{independently
verified to be buggy}. Using a paired set of verified-good patches and a
signal-detection analysis~\cite{green1966sdt,macmillan2005detection}, we separate a
lowered \emph{approval bar} from a loss of the ability to tell buggy code from
correct. This separates ``the reviewer approves more of everything'' from ``the
reviewer stops detecting the bug.'' Earlier framing and sycophancy work does not
make that distinction, and the distinction points to a more specific design problem.

\medskip
\noindent\textit{D. Cognitive bias and over-reliance on automation.}
We see similar behavior in human decision-making. Anchoring (letting an initial,
even irrelevant, value bias a judgment~\cite{tversky1974judgment}) is like a
reviewer letting a confident claim set its expectation for the code, and such
biases have been documented in software engineering~\cite{mohanani2020cognitive}.
Over-reliance on automation, where people accept automated outputs without enough
scrutiny, is a long-studied problem~\cite{parasuraman1997humans,skitka1999automation,parasuraman2010complacency}. It still shows up
in AI-assisted decision-making~\cite{vasconcelos2023explanations}, and in
AI-assisted coding in particular: developers write less secure code yet report more
trust in the assistant~\cite{perry2023insecure}. Designs that make a person stop and
think rather than just accept the output, called cognitive forcing functions, can
reduce this over-reliance~\cite{bucinca2021trust}. These interventions are conceptually related to our description-discounting approach (Sec.~\ref{sec:mitigation}).

\medskip
\noindent\textit{E. LLM-as-judge.}
We also use an LLM as a measurement tool, to label whether a review names the
planted bug. Its detection labels therefore carry the same reliability concerns as
the LLM-as-judge literature~\cite{zheng2023judging,wang2024unfair,gu2024survey}. We limit that
risk by checking the judge against blind human coding (Sec.~\ref{sec:design}).

\section{Conclusion}
\label{sec:conclusion}

Holding the code fixed and varying only the pull-request description, we measured whether AI code reviewers treat that description as evidence.
Unsupported claims reliably raise approval of known-bad patches in seven of the eight original open-weight reviewers, spanning three model families.
A paired good/bad control with signal-detection analysis shows that the claims lower the approval bar, without a detectable loss of bug sensitivity.
The reviewer still distinguishes buggy code from correct code about as well, but requires less evidence before approving.
We detect no corresponding effect in Claude Sonnet or the two newer open-weight reviewers, indicating that susceptibility to this framing is model-dependent rather than universal.
The two obvious prompt-level defenses do not solve the problem. Instructing the reviewer to disregard the claims works only by rejecting far more correct code, and withholding the description raises approval of buggy code above the tentative baseline.
The vulnerability lies in the approval decision rather than in a measurable loss of bug discrimination.
This points toward combining model-derived bug signals with external verification of tests, logs, and review provenance, an approach that remains to be evaluated.
For AI code review to serve as a reliable quality gate, reviewers must distinguish contextual information from independently verified evidence.

\section*{Data Availability}
The replication package is publicly available at
\url{https://doi.org/10.6084/m9.figshare.35459512}.

\section*{Acknowledgment}
This work was supported by the Canadian Defence Academy Research Program (CDARP) through a CDARP Supplemental Award.

\bibliographystyle{IEEEtran}
\bibliography{references}

\end{document}